\documentclass[aps,pra,reprint,superscriptaddress,nofootinbib,floatfix]{revtex4-2}

\usepackage{amsmath,amssymb}
\usepackage{enumitem}
\setlist{itemsep=1pt,parsep=0pt,topsep=2pt,partopsep=0pt}
\usepackage{graphicx}
\usepackage{xcolor}
\usepackage{tikz}
\usetikzlibrary{arrows.meta,calc}
\usepackage{pgfplots}
\makeatletter\input{pgfplotstable.code.tex}\makeatother
\pgfplotsset{compat=1.17}
\usepackage{listings}
\usepackage[colorlinks,allcolors=blue!50!black]{hyperref}

\newcommand{\ket}[1]{\lvert #1\rangle}

\pgfplotsset{
  qplot/.style={width=\linewidth,height=0.78\linewidth,
    tick label style={font=\scriptsize},label style={font=\footnotesize},title style={font=\footnotesize},
    legend style={font=\scriptsize,draw=none,fill=white,fill opacity=0.85,text opacity=1,inner sep=1pt,
      legend cell align=left,row sep=-1.5pt},
    grid=major,grid style={black!12},unbounded coords=jump,
    xtick={3,5,7,11,21},xticklabels={3,5,7,11,21},minor xtick={9,13,17},xmin=2.6,xmax=24,xlabel={distance $d$},
    ytick distance=10^1,
    every axis plot/.append style={semithick,mark size=1.3pt}},
  ours/.style={black,mark=*},
  ours2/.style={black,mark=triangle*,densely dotted},
  ours3/.style={black,mark=diamond*,dashdotted},
  ours4/.style={black,mark=x,loosely dashed},
  theirs/.style={black!55,mark=square,dashed,mark options={solid}},
  theirs2/.style={black!55,mark=triangle,densely dotted,mark options={solid}},
  theirs3/.style={black!55,mark=diamond,dashdotted,mark options={solid}},
  eb/.style={error bars/.cd,y dir=plus,y explicit,error bar style={line width=0.3pt},error mark options={rotate=90,mark size=1pt,line width=0.3pt}},
  table/col sep=comma,table/comment chars={\#},
}

\pgfplotstableread[col sep=comma,row sep=\\]{
x,mwpm,mwpm_max,pymatching,pymatching_max,correlated,correlated_max,pymatching_corr,pymatching_corr_max,uf,uf_max\\
3,3.80651e-08,3.90904e-08,4.81914e-08,5.00252e-08,6.35888e-08,6.46679e-08,1.06861e-07,1.08966e-07,2.65896e-08,2.79568e-08\\
5,1.74057e-07,1.79855e-07,2.68426e-07,2.84408e-07,3.62274e-07,3.66166e-07,6.7723e-07,6.87019e-07,1.40503e-07,1.41991e-07\\
7,4.95085e-07,5.09998e-07,7.73356e-07,7.95141e-07,1.08996e-06,1.11603e-06,2.06472e-06,2.13916e-06,4.15327e-07,4.19024e-07\\
9,1.07934e-06,1.11036e-06,1.68544e-06,1.73779e-06,2.46902e-06,2.51666e-06,4.53032e-06,4.8504e-06,9.50294e-07,9.54807e-07\\
11,2.05737e-06,2.08786e-06,3.07849e-06,3.23211e-06,4.58243e-06,4.69395e-06,8.62039e-06,9.10314e-06,1.81757e-06,1.83187e-06\\
13,3.52033e-06,3.54703e-06,4.98281e-06,5.28322e-06,7.87067e-06,8.11439e-06,1.40735e-05,1.57723e-05,3.03878e-06,3.07205e-06\\
17,8.64212e-06,8.93275e-06,1.15503e-05,1.29489e-05,1.94673e-05,1.98902e-05,3.4976e-05,4.33876e-05,7.2401e-06,7.32578e-06\\
21,1.81434e-05,1.8314e-05,2.29169e-05,2.87784e-05,4.25595e-05,4.44512e-05,7.97661e-05,0.00011936,1.45937e-05,1.50163e-05\\
}\datadecmatch

\pgfplotstableread[col sep=comma,row sep=\\]{
x,bp,bp_max,bp_ldpc,bp_ldpc_max,bposd,bposd_max,bposd_ldpc,bposd_ldpc_max,bplsd,bplsd_max,bplsd_ldpc,bplsd_ldpc_max\\
3,3.97534e-06,8.58196e-06,4.75804e-06,4.85878e-06,2.32826e-06,2.34942e-06,5.04981e-06,5.14541e-06,2.29477e-06,2.37392e-06,1.52914e-05,1.58179e-05\\
5,0.000113056,0.000116699,0.00026525,0.000266445,0.000106063,0.000106541,0.000375261,0.000382949,0.000105298,0.000107695,0.000336325,0.000342888\\
7,0.000609671,0.000616734,0.00200735,0.00202349,0.000618107,0.000628412,0.00460244,0.00468255,0.00060628,0.000617764,0.00211557,0.0021443\\
9,0.00173757,0.00176283,0.00901396,0.00910331,0.00194472,0.00197271,0.0390381,0.0397357,0.00174492,0.00180266,0.00927245,0.00939693\\
11,0.00430259,0.00433556,0.0269984,0.0270597,0.00561953,0.00578452,0.218993,0.22258,0.00443247,0.00450938,0.0278702,0.0280311\\
13,0.00866414,0.00897943,0.0469528,0.047575,0.0120571,0.0122651,nan,nan,0.00907916,0.00939958,0.0483844,0.0498006\\
17,0.035255,0.0361188,0.220931,0.221612,0.0758105,0.0807496,nan,nan,0.0367693,0.0394262,0.226145,0.232514\\
21,0.0748145,0.0841587,0.485748,0.493678,0.237422,0.246279,nan,nan,0.0753372,0.0850125,0.472976,0.505207\\
}\datadecbp

\pgfplotstableread[col sep=comma,row sep=\\]{
x,tesseract,tesseract_max,tesseract_ref,tesseract_ref_max,trellis,trellis_max,tn,tn_max,mld,mld_max\\
3,4.88401e-07,6.23028e-07,1.22933e-05,1.3122e-05,0.00072705,0.000773989,0.00191563,0.00194942,2.48833e-05,2.51154e-05\\
5,4.56302e-06,4.93958e-06,0.000197663,0.000199412,0.00728959,0.00749974,0.267532,0.269281,0.000102738,0.000105689\\
7,2.00618e-05,2.08973e-05,0.00094055,0.0016798,0.0217896,0.0219684,1.38088,1.38524,0.000185409,0.000185941\\
9,6.18766e-05,6.71218e-05,0.00258365,0.00303811,0.0550135,0.0553079,4.17331,4.18103,0.000268434,0.000269572\\
11,0.000167783,0.000206192,0.00585864,0.00597019,0.116256,0.116599,nan,nan,0.000350798,0.000351148\\
13,0.000649225,0.000679629,0.0150297,0.0156029,0.195823,0.196667,nan,nan,0.000431523,0.000435821\\
17,0.00169847,0.00174896,0.0427989,0.0434466,0.572692,0.573893,nan,nan,0.000593265,0.000598096\\
21,0.00622347,0.00672928,0.143789,0.14824,1.36861,1.3729,nan,nan,0.000759046,0.000777646\\
}\datadecsearch

\lstdefinestyle{code}{language=Python,basicstyle=\footnotesize\ttfamily,columns=fullflexible,keepspaces=true,
  numbers=left,numberstyle=\scriptsize\color{black!45},numbersep=8pt,
  frame=lines,framesep=4pt,rulecolor=\color{black!40},
  keywordstyle=\color[HTML]{007020}\bfseries,commentstyle=\color[HTML]{60A0B0}\itshape,
  stringstyle=\color[HTML]{4070A0},showstringspaces=false}
\newcounter{code}
\newcommand{\codecaption}[2]{\par\vspace{4pt}{\centering\small Code~\refstepcounter{code}\thecode.\ #1\label{#2}\par}}

\begin{document}

\title{A Clifford simulator for quantum error correction under non-Pauli device noise}

\author{Manav Seksaria}
\email[Corresponding author: ]{manavs@ee.iitm.ac.in}
\affiliation{Department of Electrical Engineering, Indian Institute of Technology Madras, Chennai, India}
\author{Anil Prabhakar}
\email{anilpr@ee.iitm.ac.in}
\affiliation{Department of Electrical Engineering, Indian Institute of Technology Madras, Chennai, India}

\date{\today}

\begin{abstract}
Quantum error correction workflows face two persistent bottlenecks: a physics gap, where fast Pauli-frame simulators rely on distorting Pauli twirls to approximate realistic non-Pauli device noise, and a fragmentation gap across separate simulators, detector error model (DEM) builders, decoders, and noise-calibration tools.
We present \texttt{qliff}, a library that compiles a Clifford circuit and its physical noise model once into a unified program.
Without twirling, its frame sampler tracks reset branches (amplitude damping), leakage, atom loss, hidden-state correlated noise, and coherent over-rotations up to fourth order, falling back to a stratified quasi-probability tableau sampler for signed-weight channels.
The same program drives twirl-free DEM generation with reusable structure across parameter updates, multiple integrated decoders, rare-event estimators, fault analysis and circuit rewriting, and we use it to fit noise models to the shots of devices.
On single-threaded benchmarks for a distance-11, 11-round surface-code memory, \texttt{qliff} outperforms reference implementations across every stage: frame sampling is $7.3\times$ faster than \texttt{Stim}; matching decoders are up to $2\times$ faster than \texttt{PyMatching}; BP+OSD is $39\times$ faster than \texttt{ldpc}; and $A^*$ search is $35\times$ faster than \texttt{tesseract-decoder}.
At distance 7, its fault-distance search is $180\times$ faster than \texttt{Stim}, establishing a unified, high-throughput foundation for realistic fault-tolerance studies.
\end{abstract}

\maketitle

\section{Introduction}

\subsection{Two gaps}

A study of quantum error correction samples a noisy Clifford circuit many times and decodes each shot.
A stabilizer tableau simulates such a circuit in polynomial time~\cite{aaronson2004improved}.
\texttt{Stim}~\cite{gidney2021stim} samples in bulk: it runs the tableau once for a reference run and then moves batches of Pauli frames through the circuit.
A detector error model (DEM) then lists the faults of a circuit as independent mechanisms~\cite{stimrepo}.
Several open packages provide us various kinds of decoders: \texttt{PyMatching} does minimum-weight perfect matching (MWPM)~\cite{higgott2025sparse} and correlated matching, here XPM~\cite{fowler2013correlated,pymatchingrepo}, the \texttt{ldpc} package has belief propagation (BP) with ordered-statistics decoding (OSD) or localized statistics decoding (LSD)~\cite{roffe2020decoding,hillmann2025lsd,ldpcrepo}, and \texttt{tesseract-decoder} searches for the most probable error~\cite{beni2025tesseract,tesseractrepo}.
This tool chain has two gaps.

The first, the \emph{physics gap}, is the noise.
A Pauli frame accepts only Pauli noise, and relaxation to the ground state and leakage are not Pauli channels~\cite{gidney2021stim}.
Real devices have both, along with coherent errors, atom loss and noise that is correlated in spacetime.
The usual answer is a Pauli twirl~\cite{garner2025exact}, the average of a channel over conjugation by all Paulis.
However, the twirl can distort relaxation~\cite{garner2025exact} and coherent errors~\cite{hines2026beyond}.
The exact answer would require us to write a channel as a signed mixture of stabilizer operations, which Refs.~\cite{bennink2017unbiased,garner2025exact} sample with one tableau for each shot, and a tableau takes more time than a frame (Sec.~\ref{sec:perfdem}).

The second, the \emph{issue of fragmentation}, is the separation of the tools.
The sampler, the DEM, each decoder, and the noise parameters of a device come from different tools with different formats.
A user who wants the logical error rate of a code on a given device must write the noise model of that device by hand, and no tool of Sec.~\ref{sec:prior} fits a non-Pauli noise model to the shots of the device.

\begin{figure*}[t]
\centering
\resizebox{0.9\textwidth}{!}{%
\begin{tikzpicture}[x=1mm,y=1mm,font=\footnotesize,
  box/.style={draw,rounded corners=1.5pt,align=center,inner sep=2pt,minimum height=8mm,minimum width=#1,semithick},
  box/.default=22mm,
  inp/.style={box=#1,fill=blue!14,draw=blue!60!black},
  inp/.default=22mm,
  prog/.style={box=#1,fill=black!22,draw=black},
  prog/.default=22mm,
  dat/.style={box=#1,fill=orange!22,draw=orange!70!black},
  dat/.default=22mm,
  res/.style={box=#1,fill=green!18,draw=green!45!black},
  res/.default=22mm,
  arr/.style={-{Stealth[length=1.8mm]},semithick},
  fall/.style={arr,dashed},
  back/.style={arr,dotted,thick}]
  \node[circle,fill=black,inner sep=2.2pt] (st) at (0,0) {};
  \node[font=\scriptsize\bfseries,anchor=south] at (0,2.6) {start};
  \node[inp=17mm] (code) at (17,0) {Code};
  \node[inp=17mm] (noise) at (39,0) {Noise};
  \node[prog=21mm] (prog) at (69,0) {Program};
  \node[prog=24mm] (frame) at (101,9) {Frame sampler};
  \node[prog=24mm] (tab) at (101,-9) {Tableau sampler};
  \node[dat=17mm] (shots) at (130,0) {Shots};
  \node[res=21mm] (dec) at (157,0) {Decoders};
  \node[prog=17mm] (dem) at (84,-24) {DEM};
  \node[res=26mm] (ana) at (84,-42) {Fault analysis,\\ rewriting};
  \node[dat=24mm] (real) at (13,-24) {Device shots};
  \node[res=17mm] (fit) at (39,-24) {Fit};
  \draw[arr] (st) -- (code);
  \draw[arr] (code) -- (noise);
  \draw[arr] (noise) -- node[above,font=\scriptsize] {compile} (prog);
  \draw[arr] (prog.east) -- ++(4,0) |- (frame.west);
  \draw[arr] (prog.east) -- ++(4,0) |- (tab.west);
  \draw[fall] (frame) -- node[right,font=\scriptsize,inner sep=2pt] {fallback} (tab);
  \draw[arr] (frame.east) -- ++(3.5,0) |- (shots.west);
  \draw[arr] (tab.east) -- ++(3.5,0) |- (shots.west);
  \draw[arr] (shots) -- (dec);
  \draw[arr] (prog.south) |- (dem.west);
  \draw[arr] (dem.east) -| (dec.south);
  \draw[arr] (dem) -- (ana);
  \draw[arr] (real) -- (fit);
  \draw[back] (fit.north) -- (noise.south);
  \node[font=\scriptsize\bfseries,anchor=west] at (112,-33) {legend};
  \foreach \x/\y/\c/\l in {112/-38/blue!14/Input, 136/-38/black!22/Program, 112/-44/orange!22/Shots, 136/-44/green!18/Result}
    {\draw[fill=\c,rounded corners=0.6pt] (\x,\y-1.4) rectangle (\x+6,\y+1.4); \node[font=\scriptsize,anchor=west] at (\x+8,\y) {\l};}
\end{tikzpicture}
}
\caption{The flow of qliff, from the start at the left.
The dashed arrow is the fallback of a shot from the frame sampler to the tableau sampler.
The dotted arrow is a noise model that we fit to the shots of a device.
DEM is the detector error model.}
\label{fig:arch}
\end{figure*}
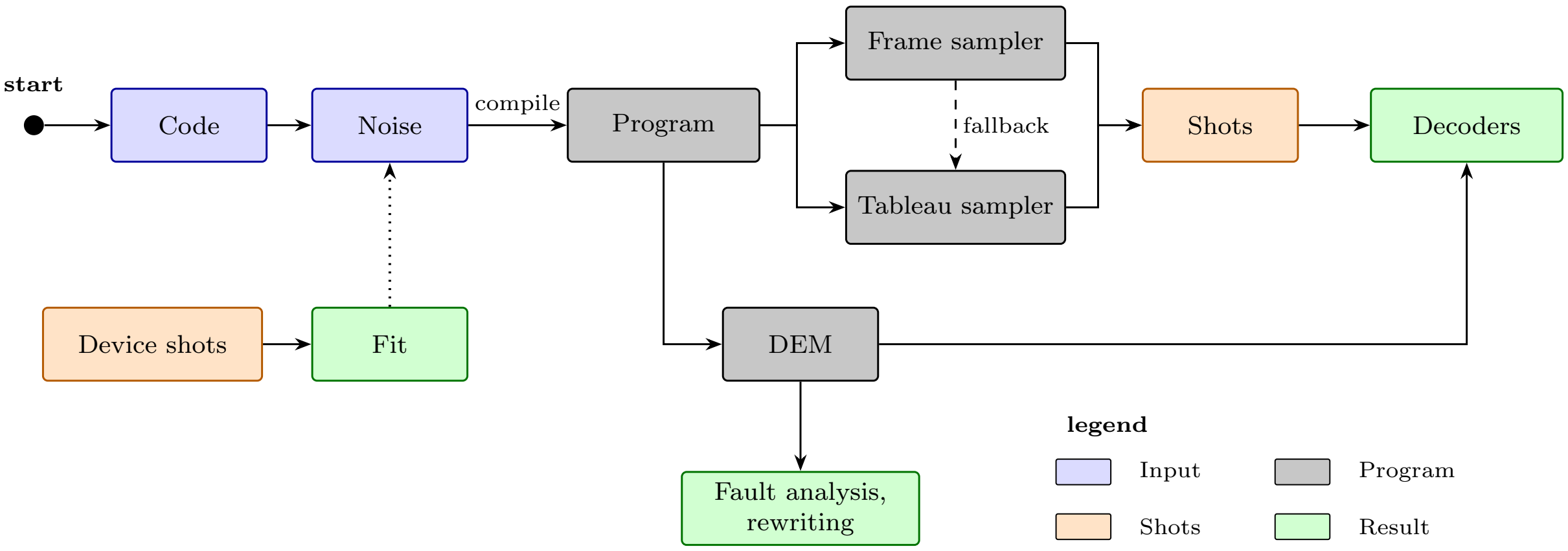

This work presents qliff\footnote{\url{https://github.com/plutoniumm/qliff}}, a library that addresses both gaps with one compiled program (Fig.~\ref{fig:arch}).
\subsection{Thesis and main results}

A circuit and its noise are compiled once into four tables, which hold both Pauli and non-Pauli noise in a single format.

\texttt{Stim}, \texttt{PyMatching}, the \texttt{ldpc} package and \texttt{tesseract-decoder} are the \emph{reference tools} of this work.
For a surface-code memory of distance 11 on one processor thread, each reference tool is slower than qliff, in some cases by multiple orders (Table~\ref{tab:headline}).
Section~\ref{sec:perf} gives the times, the other distances and the conditions. Our key contributions are:
\begin{enumerate}
\item qliff, a Clifford simulator that samples relaxation, leakage, atom loss and coherent errors without a Pauli twirl; with Pauli noise, it samples each shot faster than \texttt{Stim} (Table~\ref{tab:headline}).
\item A frame sampler that follows each shot as a change from one noiseless reference, even after a reset or a leak that occurs in only some shots (Secs.~\ref{sec:reset} and~\ref{sec:leak}).
\item Coherent errors that add in angle and not in probability: rotations with the same effect on the detectors are combined before they become a probability, so the result follows the exact value very closely even where a twirl  diverges (Sec.~\ref{sec:turn}, Fig.~\ref{fig:expect}).
\item Decoders, fault analysis and circuit rewriting tools (Secs.~\ref{sec:codes} and~\ref{sec:forensics}).
\item A noise model fitting method that replicates the physical behaviour of a device in a simulator, up to a measured accuracy~\cite{arc}.
\end{enumerate}

\begin{table}[tb]
\caption{The ratio in each row is the time of the reference implementation divided by the time taken by qliff on a single thread, for a surface-code memory of distance $d=11$ and 11 rounds in one basis.
Section~\ref{sec:perf} gives the ratios at other distances.}
\label{tab:headline}
\begin{ruledtabular}
\begin{tabular}{llr}
Operation & Reference tool & Ratio \\
\colrule
\multicolumn{3}{l}{Sampling of one shot} \\
Frame sampler & \texttt{Stim} & 7.3 \\
Tableau sampler & \texttt{Stim} & 3.0 \\
\colrule
\multicolumn{3}{l}{Computation of one DEM} \\
First computation & \texttt{Stim} & 3.3 \\
New parameters & \texttt{Stim} & 58 \\
\colrule
\multicolumn{3}{l}{Decoding of one shot} \\
MWPM & \texttt{PyMatching} & 1.5 \\
XPM & \texttt{PyMatching} & 1.9 \\
BP & \texttt{ldpc} & 6.3 \\
BP+OSD & \texttt{ldpc} & 39 \\
BP+LSD & \texttt{ldpc} & 6.3 \\
A$^*$ search & \texttt{tesseract-decoder} & 35 \\
\end{tabular}
\end{ruledtabular}
\end{table}

\subsection{Background and positioning}
\label{sec:prior}

Table~\ref{tab:features} compares qliff with seven tools. Its last row is a feature that qliff does not have.

\begin{table*}[t]
\caption{Features of qliff and of other tools.
We refer to ~\cite{gidney2021stim,stimrepo} for \texttt{Stim}, ~\cite{aerrepo} for \texttt{Qiskit Aer} (\texttt{Aer}), ~\cite{cirqrepo} for \texttt{Cirq} and Refs.~\cite{johansson2012qutip,qutiprepo} for \texttt{QuTiP}.
\texttt{Aer} has the coherent rotation as the $T$ gate of its extended-stabilizer method, and \texttt{Cirq} has the GPU through \texttt{qsim}~\cite{qsimrepo}.
The decoder packages are \texttt{PyMatching}~\cite{higgott2025sparse,pymatchingrepo}, \texttt{ldpc}~\cite{roffe2020decoding,ldpcrepo} and \texttt{tesseract-decoder}~\cite{beni2025tesseract,tesseractrepo}.}
\label{tab:features}
\begin{ruledtabular}
\begin{tabular}{lcccccc}
Feature & qliff & \texttt{Stim} & \texttt{Aer} & \texttt{Cirq} & \texttt{QuTiP} & Decoder packages \\
\colrule
Stabilizer simulation in polynomial time & \checkmark & \checkmark & \checkmark & \checkmark & -- & \checkmark \\
Bulk sampling by Pauli frames & \checkmark & \checkmark & -- & -- & -- & -- \\
In the stabilizer simulator: & & & & & & \\
\quad relaxation as a reset branch & \checkmark & -- & \checkmark\footnotemark[1] & -- & -- & -- \\
\quad coherent rotation & \checkmark & -- & \checkmark & -- & -- & -- \\
\quad leakage and atom loss & \checkmark & --\footnotemark[2] & -- & -- & -- & -- \\
\quad noise with a hidden state & \checkmark & -- & -- & -- & -- & -- \\
DEM from a circuit & \checkmark & \checkmark & -- & -- & -- & \checkmark \\
MWPM decoder & \checkmark & -- & -- & -- & -- & \checkmark \\
Union-find decoder & \checkmark & -- & -- & -- & -- & \checkmark \\
BP decoders & \checkmark & -- & -- & -- & -- & \checkmark \\
Search and Max Likelihood decoders & \checkmark & -- & -- & -- & -- & \checkmark \\
GPU & \checkmark & -- & \checkmark & \checkmark & \checkmark & -- \\
Soft measurement values as decoder input & -- & -- & -- & -- & -- & \checkmark \\
\end{tabular}
\end{ruledtabular}
\footnotetext[1]{For a coherence time $T_2$ that is not longer than the relaxation time $T_1$, as a mixture of resets and unitary gates. The stabilizer method has a reset operation.}
\footnotetext[2]{The circuit format has tagged errors that another simulator can read as leakage.}
\end{table*}

Separate earlier works cover noise kinds other than independent Pauli faults: relaxation as a reset branch, with a tableau for each shot~\cite{garner2025exact} or in frames with a predicted reference~\cite{hou2026quasistim}; leakage, crosstalk and stray interactions after a twirl~\cite{google2023suppressing}; correlated Pauli faults from hidden Markov models~\cite{kam2026spatiotemporal}; and Markovian errors with small rates, mapped to a DEM~\cite{hines2026beyond}.
A density-matrix simulation takes any channel and is limited to small codes~\cite{obrien2017quantumsim}.
qliff puts these noise kinds into one format and one pair of samplers.

\section{Architecture}
\label{sec:design}

The samplers, the DEM and the decoders of one study need the same inputs: the circuit, the noise at each place of the circuit, and the detectors.
qliff computes these inputs once and stores them as one program, so each tool reads the same noise.

\subsection{Front end and core}

A circuit is written once and sampled many times for shots, so the library has two parts: a front end in Python and a core in Rust.
The compiler of the front end puts the circuit on a time line, gives each noise piece its error sites and wait times, and collects the four tables into the program.
Table~\ref{tab:example} shows three of them for a circuit without leakage: the error table, the record rows and the state table.
The core holds the two samplers, the DEM and most of the decoders (Sec.~\ref{sec:machine}).

Code~\ref{lst:quick} is an example of a full end to end run of one surface code, along with noise injection and decoding.

\begin{figure}[tb]
\begin{flushleft}
\begin{lstlisting}[style=code]
from qliff.codes import surface
from qliff.decoders import mwpm, tesseract
from qliff.noise import AD, Depolarize, Readout

memory = surface(5).memory(rounds=5)   # X and Z
noise = (
  Depolarize(1e-3) 
    + AD(100e-6, 150e-6)  # T1, Tphi
    + Readout(0.01, 0.03)
)

noisy = memory.noise(noise)
shots = noisy.sample(100_000, seed=1)
mwpm(shots).fails       # {'X': 2202, 'Z': 1704}
tesseract(shots).fails  # {'X': 1697, 'Z': 1315}

dem = noisy.dem()       # 1679 and 1677 mechanisms
\end{lstlisting}
\end{flushleft}
\codecaption{A surface-code memory with depolarizing noise, relaxation, dephasing and readout errors, sampled and decoded in both bases. The comments give the output.}{lst:quick}
\end{figure}

The channel of an error site on a state $\rho$ is
\begin{equation}
\mathcal{E}(\rho)=\sum_{c=0}^{B} w_c\,\mathcal{E}_c(\rho),\quad w_0=1-\sum_{c=1}^{B} w_c , \quad w_c \in \mathbb{R}
\label{eq:table}
\end{equation}
where the branch $\mathcal{E}_0$ is the identity, each other branch $\mathcal{E}_c$ is a reset gate or a Clifford gate, and one branch occurs in each shot (Sec.~\ref{sec:signed}).
Some noise changes the strength of all noise during an experiment, as in a shot that puts the entire device in a high-noise state.
A value $m_i$ of hidden state $i$ multiplies the weights of the faults of a site that depend on it by $1+\beta_i(m_i-1)$, where $\beta_i$ is the strength, or more generally
\begin{equation}
m=\prod_i \bigl[1+\beta_i(m_i-1)\bigr].
\label{eq:chain}
\end{equation}

\begin{table}[tb]
\caption{The error table, the record rows and the state table of one round of the distance-2 surface code in the $Z$ basis:
Qubits 0 to 3 are the data qubits and qubits 4 to 6 are the check qubits.
The noise is depolarizing with $p_1=10^{-3}$ after one-qubit gates and $p_2=10^{-2}$ after two-qubit gates, a readout error, and a 10\% chance of high-noise state multiplies all fault weights by 5.}
\label{tab:example}
\newcommand{\tguide}[1]{\multicolumn{5}{@{}l@{}}{\parbox[t]{\linewidth}{\leavevmode\footnotesize\itshape\color{black!50}\raggedright\strut #1\strut}}\\}
\begin{ruledtabular}
\begin{tabular}{lllll}
\multicolumn{5}{l}{Error table}\\
\colrule
Site & Place & Qubits & Branches & $w_c$ ($10^{-4}$) \\
\tguide{`Site' is the place where a fault can occur, after the gate in `Place'. Branches: the number of Paulis on these qubits other than the $I$ with $w_c$ weights.}
\colrule
0 & after H & 4 & 3 & 3.33 \\
3 & after CX & 6, 1 & 15 & 6.67 \\
4 & after CZ & 5, 0 & 15 & 6.67 \\
7 & after CX & 4, 0 & 15 & 6.67 \\
10 & after CZ & 5, 3 & 15 & 6.67 \\
13 & after H & 6 & 3 & 3.33 \\
\colrule
\multicolumn{5}{l}{Record rows}\\
\colrule
\multicolumn{2}{l}{Measurement} & Qubit & $p_{\mathrm m}(1|0)$ & $p_{\mathrm m}(0|1)$ \\
\tguide{One row for each measurement: the probabilities $p_{\mathrm m}(1|0)$ and $p_{\mathrm m}(0|1)$ that a qubit in $\ket{0}$ or $\ket{1}$ has a measurement error.}
\colrule
\multicolumn{2}{l}{0} & check 4 & 0.01 & 0.03 \\
\multicolumn{2}{l}{1} & check 5 & 0.01 & 0.03 \\
\multicolumn{2}{l}{3} & data 0 & 0.01 & 0.03 \\
\multicolumn{2}{l}{6} & data 3 & 0.01 & 0.03 \\
\colrule
\multicolumn{5}{l}{State table}\\
\colrule
\multicolumn{2}{l}{Hidden state} & Value & Multiplier $m_i$ & Start probability \\
\tguide{Each row is a value, with the multiplier $m_i$ of the fault weights in Eq.~\eqref{eq:chain} and the probability that a shot starts with it.}
\colrule
\multicolumn{2}{l}{0} & 0 & 1 & 0.9 \\
\multicolumn{2}{l}{0} & 1 & 5 & 0.1 \\
\end{tabular}
\end{ruledtabular}
\end{table}

\section{Core algorithms}

\subsection{Pauli frames}
\label{sec:frames}

A Pauli frame updates only the qubits that a gate acts on, so one gate takes a constant number of operations. A tableau takes time proportional to the number of qubits per gate and memory proportional to its square~\cite{gidney2021stim}.
The frame sampler runs the circuit once without noise to get a reference sample, from where all Pauli noisy runs are only frame sample differences.
Our frame sampler differs from \texttt{Stim} in two ways.
\texttt{Stim} saves each measurement flip, and at a detector instruction it reads the saved flips and adds them up.
qliff's frame sampler adds each flip to the bits of its detectors when it is measured, so it saves no records unless asked.
For a detector that is the parity of two measurements, \texttt{Stim} saves both flips and adds them later, and the frame sampler adds each one to the same detector bit when it is measured.

A Hadamard gate turns $X$ into $Z$ and $Z$ into $X$.
\texttt{Stim} swaps the two rows of bits of the qubit, which moves the bits of every shot.
qliff merely swaps the names of the two rows.

\subsection{Non-Pauli noise}
\label{sec:nonpauli}

The frame sampler assumes that each shot is the reference with a Pauli applied, the frame.
Four kinds of noise break this: a reset that occurs in only some shots, a leaked qubit ($|11\rangle\rightarrow|02\rangle$), a channel with a negative weight, and a small coherent rotation.

\subsubsection{Reset branches}
\label{sec:reset}

The frame sampler simulates a shot as a noiseless run of the circuit, the reference, followed by a Pauli error. A Pauli error can change the sign of a stabilizer of the reference state, but it cannot create or remove one.

A reset that occurs in only some shots, such as an amplitude decay, can create one. Take a qubit $q$ for which $Z_q$ is not a stabilizer of the reference state, so a $Z_q$ measurement on the reference has a random outcome. After a reset of $q$ in some shot, $Z_q$ is a stabilizer of the state of that shot. No Pauli error applied to the reference reproduces this state, so a frame does not describe the shot.

For such a shot we store the new stabilizer as a constraint $C=(-1)^{x}Z_q$, where $x$ is the $X$ bit of the frame on $q$. A later measurement of $Z_q$ has two cases. If $Z_q=\pm\,s\prod_{j\in J}C_j$ for a stabilizer $s$ of the reference and constraints $C_j$ of the shot, the outcome is that sign. If $Z_q$ anticommutes with a constraint $C_j$, the outcome is random and $C_j$ is removed. A gate leaves the constraints unchanged, because they are written in the basis of the reference, and that basis moves with the gates. A shot without such a reset has no constraints.

\subsubsection{Leakage and atom loss}
\label{sec:leak}

The gates of a circuit are defined on the two states of a qubit.
A leaked qubit, or a qubit whose atom is lost, is outside these states, with several branching behaviours.
\begin{itemize}
  \item A two-qubit gate on a pair in $|11\rangle$ leaks one of its qubits with probability $p_{\mathrm{leak}}$.
  \item A leaked qubit skips its one-qubit gates.
  \item A two-qubit gate with a leaked qubit is skipped, and the other qubit of the gate, the partner, can receive a rotation about a fixed axis.
  \item A measurement of a leaked qubit gives 1 with probability $p_{\mathrm{read}}$.
  \item A leaked qubit returns to the two states after a two-qubit gate with probability $p_{\mathrm{seep}}$, and at a reset with probability $p_{\mathrm{ret}}$.
  \item A lost atom gives a third outcome, ``lost'', and stays lost until a new atom is loaded~\cite{perrin2025atomloss}, which here happens at a reset with probability $p_{\mathrm{refill}}$.
\end{itemize}

A leaked qubit does not take part in a two-qubit gate, while the reference applies the gate.
To keep the shot a frame, the sampler fixes the value of the leaked qubit and stores it as a constraint.
With that value fixed, the gate acts on the partner as a Pauli operator $P$.
Skipping the gate in the shot then differs from the reference by $P$, which the frame absorbs.

\subsubsection{Signed weights and the tableau sampler}
\label{sec:signed}

Some channels are quasi-probability distributions, such as a rotation by a general angle.
A negative weight is not a valid probability, so these channels fall back to the tableau sampler.
The tableau sampler stores one inverse tableau~\cite{gidney2021stim} for each shot and samples every site of Eq.~\eqref{eq:table}.
At a \emph{signed site}, a site with a negative weight, it draws branch $c$ with probability $|w_c|/\Gamma$, where $\Gamma=\sum_{c=0}^{B}|w_c|$, and multiplies the weight of the shot by $\Gamma\,\mathrm{sgn}(w_c)$~\cite{bennink2017unbiased}.
Over such \emph{signed shots}, the weighted mean of an outcome is an unbiased estimate of its probability.
Its variance grows as $\prod_s\Gamma_s^2$ over the signed sites $s$~\cite{bennink2017unbiased}.

For example, a rotation by an angle $\phi$ about $Z$ is
\begin{equation}
\mathcal{R}_\phi(\rho)=\sum_{k=0}^{3} w_k\,S^k\rho\,S^{-k},
\label{eq:rot}
\end{equation}
with $\sum_k w_k=1$ and $\sum_k w_k\,i^k=e^{i\phi}$.
For $0\le\phi\le\pi/4$ the weights are
\begin{align*}
w_2=w_3&=\tfrac14\,(1-\cos\phi-\sin\phi),\\
w_0&=w_2+\cos\phi,\\
w_1&=w_2+\sin\phi,
\end{align*}
and
\begin{equation*}
\Gamma=w_0+w_1-2w_2=\cos\phi+\sin\phi,
\end{equation*}
equal to that of the decomposition into $I$, $Z$ and $S$ of~\cite{bennink2017unbiased}.
For the $T$ gate, $\phi=\pi/4$ and
\begin{align*}
(w_0,w_1,w_2,w_3)&=(0.604,\,0.604,\,-0.104,\,-0.104),\\
\Gamma&=\sqrt{2},
\end{align*}
so each $T$ gate doubles the variance.

The variance of a signed estimate can be reduced by stratifying the shots by their fault count $k$~\cite{myers2025general}, here for an expectation $\langle f\rangle$ of a Pauli.
With the identity weight $a_i$ and the summed fault weight $b_i=1-a_i$ of site $i$, the signed mass of stratum $k$ is computed, not sampled: $m_k=[x^k]\prod_i(a_i+b_ix)$, the coefficient of $x^k$ in the product.
In stratum $k$, every shot has the weight $\Gamma P(k)\,\sigma$, where $\Gamma=\prod_i\Gamma_i$, $\sigma=\pm1$ is the product of the signs of the chosen fault branches, and $P(k)$ is the probability of $k$ faults under the draw above.
With the known mean sign $r_k=m_k/(\Gamma P(k))$ as a control variate,
\begin{equation*}
\widehat{\langle f\rangle}=\sum_k\Gamma P(k)\,\overline{y_k},\qquad y=\sigma f-\beta\,(\sigma-r_k),
\end{equation*}
where $\beta$ is the variance-optimal coefficient, computed leaving one shot out.
The number $n_k$ of shots of stratum $k$ follows Neyman allocation, $n_k\propto P(k)\,\sigma_k$, with the standard deviation $\sigma_k$ of $y$ from a small pilot sample.
The stratum $k=0$ is exact.
Stratifying does not lower $\Gamma$, so the variance that the signs add stays.

\subsubsection{Over-rotations}
\label{sec:turn}

A coherent over-rotation by an angle $\theta$ about a unit axis $\hat n$ is the unitary
\begin{align*}
U&=u_0\,I-i\,(u_xX+u_yY+u_zZ),\\ 
u_0&=\cos\tfrac\theta2,\quad (u_x,u_y,u_z)=\hat n\,\sin\tfrac\theta2 .
\end{align*}
For one qubit, $U$ is the unit quaternion $q=(u_0,\mathbf u)$.
A turn $q_1=(b_0,\mathbf b)$ followed by a turn $q_2=(a_0,\mathbf a)$ is the quaternion product
\begin{equation*}
q_2q_1=\bigl(a_0b_0-\mathbf a\cdot\mathbf b,\;a_0\mathbf b+b_0\mathbf a+\mathbf a\times\mathbf b\bigr).
\end{equation*}

At each of its gates, a qubit turns by $\theta=\mu+s+\eta$ about its axis, with a fixed angle $\mu$, a shot angle $s\sim\mathcal N(0,\sigma_s)$ that is the same at all gates of a shot, and a gate angle $\eta\sim\mathcal N(0,\nu)$ that is new at each gate.
Each of the axes $X$, $Y$ and $Z$ has its own $\mu$.
Each two-qubit gate also has a fixed error $e^{-iH/2}$ after it, with $H=\zeta\,ZZ+a\,ZI+b\,IZ+\tfrac c2(XX+YY)$.
The four angles $\zeta$, $a$, $b$ and $c$ are set by the user or by a fit.

A small over-rotation at every gate, written as in Eq.~\eqref{eq:rot}, gives too many signed sites, so the frame sampler uses a method with no signed weights.
Over-rotations whose errors flip the same detectors and observables are combined into one rotation, by multiplying their unitaries.
The non-identity amplitude $\alpha$ of the product gives the flip probability $|\alpha|^2$.
For rotations about the same axis the angles add, $\theta=\sum_l\theta_l$, and the flip probability is $\sin^2(\theta/2)$.
The interference of two error paths that differ by a stabilizer is kept up to fourth order in the angles.
Sets of three or more errors are sixth order and are therefore left out.
We stop at fourth order because it stays accurate at a relatively high error rate of 10\%, even in simulations of low numerical precision such as \texttt{fp4}.

\subsection{Detector error model without a twirl}
\label{sec:dem}

A decoder and a fit read the DEM, so the DEM must hold the non-Pauli noise of the program.
Mechanism $i$ of a DEM has a probability $q_i$, a set of detectors that it flips and a set of observables that it flips~\cite{stimrepo}.
\texttt{Stim} computes a DEM by a pass that goes backward through the circuit and tracks which detectors an $X$ or a $Z$ on each qubit flips~\cite{stimrepo}.
The DEM keeps the products of fault probabilities up to second order and omits terms of third order and higher.
We use the same backward pass and differ in three points.

\emph{No twirl.}
A site of Paulis is used as it is.
A reset branch enters the DEM as the Paulis that have the same effect on the state of its qubit without noise:
\begin{itemize}
\item On a qubit that is $\ket{0}$ in every shot without noise, a reset to $\ket{0}$ does nothing.
\item On a qubit that is $\ket{1}$, it is a flip with the full weight of the branch.
\item On a qubit whose $Z$ is random, it is an $X$, a $Y$ or a $Z$, each with a quarter of the weight.
\end{itemize}

\emph{Combination.}
The branches of one site exclude each other, so their probabilities add.
Different sites are independent, so two probabilities $q_1$ and $q_2$ for the same flips combine to $q_1+q_2-2q_1q_2$.
Example: a qubit in $\ket{0}$ is measured two times, and one detector compares the two records.
With $p_{\mathrm m}(1|0)=0.01$, the mechanism has $q=0.01+0.01-2(0.01)^2=0.0198$.

\emph{Structure and parameters.}
The backward pass reads no parameter of the noise.
The structure of the DEM is computed once, and new parameters change only the probabilities $q_i$.

Some noise needs additional rules in the DEM:
\begin{itemize}
\item A gate omission flips some detectors and makes $k$ others random. The DEM holds it as $2^k$ mechanisms of equal probability.
\item A site that depends on a hidden state uses the mean of $m$ in Eq.~\eqref{eq:chain}.
\item The exact rotation of Eq.~\eqref{eq:rot} and leakage are not in the DEM. For the rotation, the library reports an error.
\end{itemize}

Union-find, MWPM and XPM need mechanisms that flip two detectors or fewer.
The DEM splits a larger mechanism along its $X$ part and its $Z$ part where the site permits.
If not, it uses the most probable set of smaller mechanisms that gives the same flips.

\subsection{Threads and processors}
\label{sec:machine}

The samplers use all processor cores.
The random numbers of a unit of 64 shots on the frame path, or of one shot on the tableau path, are keyed by the number of the unit, as in a counter-based generator~\cite{salmon2011}, so one seed gives the same shots with any number of threads.

The library chooses between the processor cores and a GPU for each call, from an estimate of the run time that depends on the size of the program and the number of shots.
The estimate uses one measurement of the machine: the thread count and the points where the GPU is faster.
The accelerator hardware is used as follows.
\begin{itemize}
\item \textbf{CUDA GPU (NVIDIA):} both samplers, the BP decoders and the tensor-network decoder, with the precision of the processor.
\item \textbf{Metal GPU (Apple):} the frame sampler, and the tableau sampler for unsigned programs. BP computes with a lower precision and an error bound on each message, and returns a decision only where the bound proves that the processor gives the same decision. The other shots go to the CPU.
\item \textbf{Vulkan GPU:} the frame sampler. The BP and tensor-network decoders stay on the processor, if the GPU has no 64-bit floats.
\item \textbf{NPU:} not used, because it computes with low precision.
\end{itemize}
On a GPU, the frame sampler gives other shots from the same distribution for the same seed.

\section{Platform}
\label{sec:platform}

\subsection{Noise and device models}
\label{sec:noise}

\emph{Device models.}
A device model is a noise with one value of each parameter for each qubit, coupler, and gate which holds the:
\begin{itemize}
\item Parameters of the noise channels.
\item Layout of the device.
\item Duration of each operation.
\item Way the device runs a circuit, for example a measurement without a reset.
\end{itemize}
A user declares a device model: its layout, the parameters for each qubit and each coupler, and the duration of each operation.
A device model finds a subgraph of its layout that holds a circuit, with each two-qubit gate on a coupler, and it rejects circuits that it cannot hold.

Code~\ref{lst:device} is an example that defines a device model, with three qubits in a line, and some noise channels.

\begin{figure}[tb]
\begin{flushleft}
\begin{lstlisting}[style=code]
from qliff import Circuit
from qliff.devices import Device
from qliff.noise import AD, Depolarize, Readout
from qliff.noise.base import Layout

dev = Device(
    Depolarize(1e-4, {(0, 1): 3e-3, (1, 2): 5e-3}),
    AD([80e-6, 90e-6, 70e-6], 100e-6),  # T1, Tphi
    Readout(0.01, 0.03),
    name="lab.line3", layout=Layout(3, [(0, 1), (1, 2)]),
    source="our calibration", date="2026-11-14"
)

ghz = Circuit(3).H(0).CX(0, 1).CX(1, 2).M(0, 1, 2)
counts = ghz.noise(dev).sample(10_000, seed=1).counts()

counts["000"] + counts["111"]  # 9228
\end{lstlisting}
\end{flushleft}
\codecaption{A device model of the user with three qubits in a line and two couplers, used as the noise of a circuit. The comment gives the output: the number of the $10^4$ shots whose three outcomes are equal.}{lst:device}
\end{figure}

\subsection{Codes, logical operations and decoders}
\label{sec:codes}

Code builders are part of the library, so the circuit of a code, its noise and its decoder use one format.
A code builder gives the checks and the logical operators of a code.
Builders exist for these codes:
\begin{itemize}
\item the surface code, rotated and unrotated.
\item the repetition code.
\item the toric code.
\item the colour code on a torus, and two more codes on triangular lattices.
\item the Bacon-Shor code.
\item hypergraph-product codes.
\item bivariate-bicycle codes~\cite{bravyi2024bb}.
\item Clifford-deformed surface codes~\cite{dua2024cdsc}.
\item Arbitrary user defined stabilizers or gauge operators' codes.
\end{itemize}

\emph{Decoders.}
Decoders differ in the codes and the noise that they handle and in their speed, so the library has twelve:
\begin{itemize}
\item Union-find~\cite{delfosse2021uf}.
\item MWPM~\cite{higgott2025sparse}, XPM, correlated matching~\cite{fowler2013correlated}.
\item BP~\cite{roffe2020decoding,ldpcrepo}, BP+OSD~\cite{roffe2020decoding}, BP+LSD~\cite{hillmann2025lsd}.
\item A$^*$ search~\cite{beni2025tesseract}, Beam sweep~\cite{tesseractrepo}.
\item Maximum likelihood (MLD), Tensor network~\cite{bravyi2014mld}.
\item Colour-code search.
\end{itemize}

The tensor-network decoder stores the weights of the MLD as a matrix product state of limited bond dimension, and it equals the MLD when bond dimension is unbounded. It differs from the decoder of~\cite{bravyi2014mld}, which contracts the tensor network of the surface code, such that our sweep runs over the mechanisms of any DEM.

\subsection{Small logical error rates}
\label{sec:rare}

Direct sampling needs about $1/p_L$ shots for a logical error rate $p_L$, so the library has two estimators for small logical error rates that are too small to sample.

The first is importance sampling.
It makes faults more likely: the fault probability of every site is multiplied by a factor $\lambda>1$, which the library chooses from a short pilot run.
Shots with many faults are then drawn more often than in the real circuit, so a shot with $k$ faults counts with the weight $P(k)/Q(k)$.
Here $P(k)$ is the probability of $k$ faults in the real circuit, and $Q(k)$ is the probability of $k$ faults when the fault probabilities are multiplied by the factor.
Let $f_k$ be the fraction of the shots with $k$ faults in which the decoder fails, which we take to be the same with and without the factor $\lambda$.
The weighted mean is then unbiased:
\begin{align*}
\sum_k Q(k)\,\frac{P(k)}{Q(k)}\,f_k=\sum_k P(k)\,f_k=p_L.
\end{align*}
The second is multilevel splitting in the noise strength~\cite{bravyi2013rare}.
Take a ladder of strengths $\epsilon_0>\epsilon_1>\dots>\epsilon_m$, where $\epsilon_m$ is the strength of interest and $\epsilon_0$ is large enough to count failures directly.
Then
\begin{align*}
p_L(\epsilon_m)&=p_L(\epsilon_0)\prod_{j=1}^{m}\frac{p_L(\epsilon_j)}{p_L(\epsilon_{j-1})},\\
\frac{p_L(\epsilon_j)}{p_L(\epsilon_{j-1})}&=\mathbb E\!\left[\frac{P_{\epsilon_j}(S)}{P_{\epsilon_{j-1}}(S)}\right],
\end{align*}
where $P_\epsilon(S)$ is the probability of the fault set $S$ at strength $\epsilon$.
In the average, $S$ is drawn from the fault sets that fail at $\epsilon_{j-1}$, each in proportion to its probability $P_{\epsilon_{j-1}}(S)$.
We then use Metropolis walks to draw these fault sets, each walk starting from a failure at $\epsilon_{j-1}$.

\subsection{Fault analysis and rewriting}
\label{sec:forensics}

A circuit that runs on a device raises three questions.
\begin{itemize}
  \item What noise does the device have?
  \item  Which faults make the circuit fail?
  \item Can the circuit be changed to need fewer gates for the same result?
\end{itemize}

We answer the first by fitting the noise model to the shots of the device~\cite{arc}. The tools of this section answer the other two: an analysis of the faults that flip an observable, and a rewriting of the circuit.

\emph{Fault distance.}
The fault distance~\cite{derks2025dem} is the smallest number of mechanisms that flip an observable and no detector,
\begin{equation}
d_f=\min\bigl\{\,|e| : He=0,\ Le\neq 0\,\bigr\},
\label{eq:distance}
\end{equation}
where $e_i=1$ if mechanism $i$ occurs and $e_i=0$ if not, $H$ and $L$ are the binary matrices of the detectors and of the observables that each mechanism flips.
Table~\ref{tab:distance} compares the search of qliff for $d_f$ over all mechanisms with that of \texttt{Stim}.
The two tools give the same $d_f$ in all cases, and qliff is faster from distance 5.
For a circuit with leakage, which the DEM omits, the tool adds each leak as one fault that can flip any subset of the detectors and observables that the leak can reach while it lasts, so $d_f$ is the minimum over these subsets too.

\begin{table}[tb]
\caption{Speed-up of qliff in the search for the fault distance $d_f$ of Eq.~\eqref{eq:distance}: the time of \texttt{Stim} over the time of qliff, as the mean over the $X$ basis and the $Z$ basis.
The circuits are memory experiments of $d$ rounds with depolarizing noise and readout errors of $10^{-3}$, one run each.}
\label{tab:distance}
\begin{ruledtabular}
\begin{tabular}{lc}
Circuit & Speed-up \\
\colrule
Surface, $d=3$ & 0.082 \\
Surface, $d=5$ & 5.0 \\
Surface, $d=7$ & 180 \\
\end{tabular}
\end{ruledtabular}
\end{table}

\emph{Malignant fault sets.}
We call a set of mechanisms malignant if a given decoder predicts a wrong observable for it, after the malignant sets of fault locations of~\cite{aliferis2006threshold}.
The tool lists all malignant sets of one or two mechanisms.
The sum of their probabilities is the logical error rate at leading order, computed without shots.

\emph{Rewriting.}
The library rewrites a Clifford circuit into another circuit with identical results.
It rests on the structure of the tableau: a block of Clifford gates on $n$ qubits maps each Pauli operator $P$ to a Pauli operator $UPU^\dagger$, so the images of $(X_1,\dots,X_n,Z_1,\dots,Z_n)$ fix the block up to a global phase.
The tableau is a binary $2n\times 2n$ matrix with an additional $2n$ sign bits.
The library reads this matrix for each block of a circuit and builds a new block with the same matrix from layers of gates, by Gaussian elimination over GF(2).
For blocks of up to six qubits, it also searches for the block with the fewest two-qubit gates.
If the circuit has detectors, the new block must also preserve the fault distance.
The rewrites can be scored by one of two targets, and kept only if the score improves:
\begin{itemize}
\item The logical error rate.
\item The number of gates and/or two-qubit gates.
\end{itemize}

\section{Performance}
\label{sec:perf}

\subsection{Sampling and DEM time}
\label{sec:perfdem}

The benchmarks are all run on an Apple M4 Max with 16 cores, with these packages:
\begin{itemize}
\item \texttt{stim==1.16.0}
\item \texttt{pymatching==2.4.0}
\item \texttt{ldpc==2.4.1}
\item \texttt{tesseract-decoder==0.1.1}
\end{itemize}

\begin{figure}[tb]
\centering
\includegraphics[width=\linewidth]{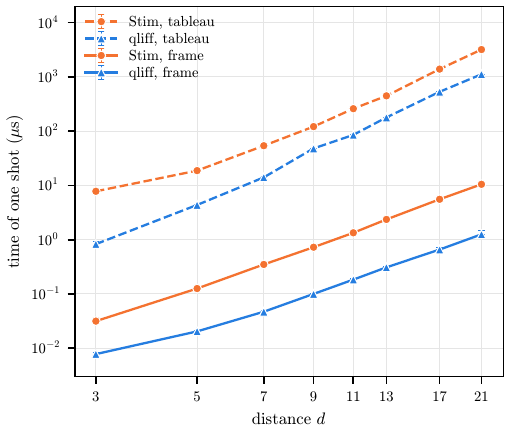}
\caption{Time of one shot against the distance $d$, for a surface-code memory of $d$ rounds in one basis, with depolarizing noise of $10^{-3}$ after each gate, on one thread.
Orange circles mark \texttt{Stim} and blue triangles mark qliff; solid lines are the frame sampler and dashed lines the tableau sampler.
We can see the growth rate for both simulators is approximately linear in log scale with qliff being the faster of the two by up to an order of magnitude.}
\label{fig:sample}
\end{figure}

Both samplers of qliff take less time for each shot than those of \texttt{Stim} at each distance, with the same noise (Fig.~\ref{fig:sample}).

\subsection{Decoding time}

The matching decoders of qliff are up to 2 times faster than \texttt{PyMatching}, and the BP decoders of qliff are about 10 times faster than the \texttt{ldpc} package on average.
The time grows with the distance at the same rate as in the reference tools, since the algorithms are the same, therefore all gains are merely because of minor constant factor gains in code.

\begin{figure}[tb]
\centering
\includegraphics[width=\linewidth]{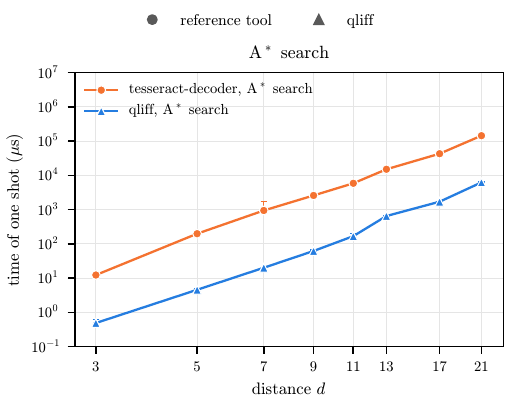}
\caption{Time to decode one shot against the distance $d$, for a surface-code memory of $d$ rounds in one basis, on one thread, with depolarizing noise of $10^{-3}$.
Orange circles mark \texttt{tesseract-decoder} and blue triangles mark qliff.
Each point is the smallest of five runs, and its bar reaches the largest.}
\label{fig:dec}
\end{figure}

The A$^*$ search of qliff is well over an order of magnitude faster than \texttt{tesseract-decoder} at $d=11$, and gains with size (Fig.~\ref{fig:dec}). The tensor-network decoder, a novel implementation, also runs at $d=11$ large cases on a GPU in a few $\mu$s for each shot on an NVIDIA GH-200.

\subsection{Accuracy of coherent noise}

\begin{figure}[tb]
\centering
\includegraphics[width=\linewidth]{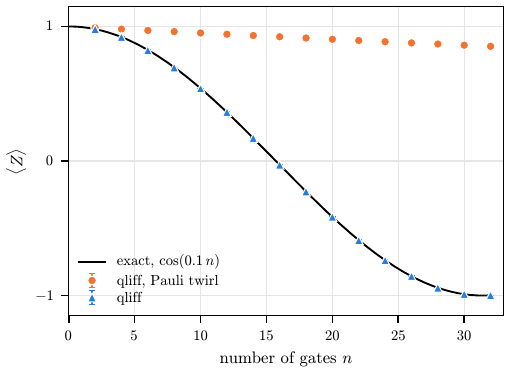}
\caption{$\langle Z\rangle$ of a qubit after $n$ gates, each an $X$ gate with an over-rotation of $0.1$~rad.
The line is the exact value $\cos(0.1\,n)$, blue triangles are qliff, and orange circles are qliff with each gate replaced by its Pauli twirl.}
\label{fig:expect}
\end{figure}

A Pauli twirl turns a coherent over-rotation into a random Pauli flip, and the error then adds up in probability and not in angle (Fig.~\ref{fig:expect}).
A qubit in $\ket{0}$ has $\langle Z\rangle=\cos(n\phi)$ after $n$ $X$ gates that each over-rotate by $\phi=0.1$~rad.
With the twirl, each gate flips the qubit with probability $\sin^2(\phi/2)$, and $\langle Z\rangle=(\cos\phi)^n$ instead.
The values of qliff agree with $\cos(n\phi)$ within 2 standard errors at every $n$, and the values of the twirl agree with $(\cos\phi)^n$ within 1 standard error.
At $n=30$ the exact value is $-0.99$ and the twirl gives $0.86$, so the twirl does not even get the sign correct, whereas qliff gives $-0.989\pm0.0005$.

\section{Conclusion}
\label{sec:conclusion}

We introduced \texttt{qliff}, a single-program platform that eliminates both the Pauli-twirl approximation and toolchain fragmentation in Clifford-based quantum error correction studies.
Our core contributions are: (1) a unified four-table representation for Pauli and non-Pauli noise, (2) a twirl-free frame sampler with signed-weight tableau fallback for relaxation, leakage, atom loss, correlated noise, and coherent over-rotations, (3) twirl-free DEM construction with parameter-independent structural reuse, (4) built-in code builders and all of the most common decoders operating on the same compiled program, and (5) fault analysis and fault-distance-preserving circuit rewriting.

Across single-threaded surface-code benchmarks ($d=11$), this architecture beats state-of-the-art reference tools by $7.3\times$ in frame sampling and $58\times$ in DEM parameter reuse over \texttt{Stim}, up to $39\times$ in belief-propagation decoding over \texttt{ldpc}, $35\times$ in $A^*$ decoding over \texttt{tesseract-decoder}, and $180\times$ in $d=7$ fault-distance search, while executing GPU tensor-network decoding in a few microseconds per shot.

Several current limitations define clear avenues for future work.
Supporting soft measurement outcomes as decoder inputs (the single capability absent relative to existing reference stacks) will extend decoding accuracy for analog readout hardware.
Incorporating leakage, exact coherent rotations, and dynamical hidden-state correlations (beyond mean multipliers) directly into the DEM will further align decoding priors with physical device noise.

On the algorithmic side, mitigating the exponential variance scaling ($\prod_s \Gamma_s^2$) of signed-weight quasi-probability sampling, extending malignant fault enumeration beyond two-mechanism sets, and scaling optimal two-qubit-gate circuit rewriting beyond six-qubit blocks will broaden applicability to larger non-Clifford and high-distance circuits.

Finally, closing precision and feature gaps on Metal and Vulkan GPUs (including signed tableau execution and cross-backend seed reproducibility) will make hardware-accelerated QEC simulation fully portable across heterogeneous compute architectures.

\section*{Author contributions}
All authors contributed equally to this work. Large language models and Grammarly were used for grammar checking and language editing, bibliographic search, checking code and calculations. The authors checked all results and are fully responsible for the work.

\begin{acknowledgments}
We would like to thank the Mphasis F1 Foundation for their financial support.
\end{acknowledgments}

\end{document}